%% file: letter.tex
\documentclass[aps,prl,twocolumn,superscriptaddress,floatfix,nofootinbib]{revtex4-2}
\usepackage{amsmath,amssymb,bm}
\usepackage{graphicx}
\usepackage{booktabs}
\usepackage{xcolor}
\usepackage{needspace}
\usepackage[colorlinks,allcolors=blue!50!black]{hyperref}

\input{numbers}

\newcommand{\vk}{\mathbf{k}}
\newcommand{\vq}{\mathbf{q}}
\newcommand{\vx}{\mathbf{x}}
\newcommand{\vn}{\mathbf{n}}
\newcommand{\cH}{\mathcal{H}}
\newcommand{\kst}{k_\star}
\newcommand{\fgw}{f_{\rm gw}}
\newcommand{\sig}{\sigma_{\ln k}}
\newcommand{\iMpc}{\,{\rm Mpc}^{-1}}
\newcommand{\TS}{T^{(2,S)}_\ell}

\newcommand{\Planck}{\textit{Planck}}
\newcommand{\ACT}{\textsc{Act}}
\newcommand{\BICEP}{BICEP/\textit{Keck}}

\newcommand{\head}[1]{\par\needspace{6\baselineskip}\medskip\noindent\textbf{#1}\par\nobreak\vspace{-2pt}}

\usepackage[capitalise]{cleveref}
\usepackage[activate={true,nocompatibility},final,kerning=true,factor=1100,stretch=10,shrink=10]{microtype}
\usepackage{academicons}
\usepackage{fontawesome5}
\definecolor{orcidlogocol}{rgb}{0.65, 0.807, 0.223}
\newcommand{\orcid}[1]{$\,$\href{https://orcid.org/#1}{\textcolor{orcidlogocol}{\faOrcid}}}

\begin{document}

\title{Probing Short-Wavelength Primordial Gravitational Waves\\ through Scalar CMB Anisotropies}
\author{Anastasios Avgoustidis\orcid{0000-0001-7247-5652}}\email{anastasios.avgoustidis@nottingham.ac.uk}
\author{Edmund J. Copeland\orcid{0000-0003-3959-6051}}\email{edmund.copeland@nottingham.ac.uk}
\author{Adam Moss\orcid{0000-0002-7245-7670}}\email{adam.moss@nottingham.ac.uk}
\author{Juhan Raidal\orcid{0009-0002-2600-3632}}\email{juhan.raidal@nottingham.ac.uk}
\date{\today}
\affiliation{School of Physics and Astronomy, The University of Nottingham, Nottingham, NG7 2RD, UK}

\begin{abstract}
  At first order in metric fluctuations, the CMB is sensitive to primordial gravitational waves with frequencies today of $f\sim10^{-19}$--$10^{-15}\,$Hz.
  We show that scalar anisotropies induced at second order extend this to $f\sim3\times10^{-14}\,$Hz ($k\sim20\iMpc$).
  Pairs of waves with nearly opposite wavevectors act on scales larger than either wavelength as a source of active stress, similar to cosmic defects, modelled with its unequal-time correlator.
For a peak of width 0.02 in $\ln k$ at $20\iMpc$, \Planck\ gives $\Omega_{\rm GW,0}h^2<8.4\times10^{-8}$ ($95\%$ C.L.). For a width of 0.5 at $10\iMpc$ it gives
$<1.1\times10^{-7}$, tighter than existing bounds.
\end{abstract}

\maketitle

\textit{Introduction.}---Primordial gravitational waves are a smoking gun for new physics in the early Universe, but have not yet been observed.
The cosmic microwave background (CMB) is directly sensitive to waves with frequencies today of $f \sim 10^{-19}$--$10^{-16}\,$Hz~\cite{Clarke:2020bil}, through a characteristic B-mode polarisation signal, which the \Planck\ and \BICEP\ experiments constrain~\cite{Planck:2018jri, BICEP:2021xfz}.
However, the direct anisotropy of a tensor mode falls off rapidly as the wavelength decreases to megaparsec scales, with frequencies of $f \sim 10^{-16}$--$10^{-14}\,$Hz~\cite{Namikawa:2019tax}.

Primordial gravitational waves also affect small-scale CMB anisotropies at second order, through their own energy-momentum tensor, which is quadratic in the tensor perturbations.
The standard approach relies on the so-called \emph{shortwave approximation}, valid for modes well inside the cosmological horizon, in which this tensor is averaged over several wavelengths~\cite{Isaacson:1968hbi,Isaacson:1968zza,Misner:1973prb}.
The average has an equation of state $w=1/3$, and is treated as an effective relativistic neutrino species with adiabatic or homogeneous initial conditions~\cite{Clarke:2020bil}.

The tensor perturbations are a random field, however, so even after averaging their energy density varies from place to place, by an amount fixed by their power spectrum and independent of the curvature perturbation.
Fluctuations in the energy density on a scale $1/q$ come from pairs of waves with nearly opposite wavevectors, $\vk_1+\vk_2=\vq$. Their product can be decomposed into a fast part and a part that changes slowly enough, at a rate $|k_1-k_2|\le q$, to drive the photon--baryon fluid.
Such tensor-induced scalar modes have previously been studied for their imprint on the matter power spectrum~\cite{Bari:2021xvf}.

Once the tensor modes enter the horizon, these fluctuations act as a stress that drives acoustic oscillations.
The scalar perturbations they induce are zero initially and are driven at all later times, so the waves are an \emph{active} source, like cosmic defects~\cite{Pen:1997ae,Durrer:2001cg}, and their imprint on the CMB follows from the unequal-time correlator (UETC) of the energy-momentum tensor.

There are two main physical differences compared to defects.
First, a defect network usually scales, so its correlator depends only on $q\tau$, where $\tau$ is the conformal time, and the network's energy density is a fixed fraction of the background. Here, the source has a fixed comoving scale $k_\star$, set by a log-normal primordial tensor spectrum, Eq.~\eqref{eq:power}, so its imprint depends on where in wavenumber the power lies. Second, the correlator of a defect network does not factorise. It has to be diagonalised, with many eigenmodes adding incoherently~\cite{Albrecht:1995bg,Pen:1997ae}.
In our case, where the scalar perturbations are induced by tensor modes, the coherence is set by the width of the tensor spectrum. A monochromatic spectrum gives a perfectly coherent source, and a broader spectrum a less coherent one, so the imprint also depends on the spectral width.
The closest relative of our source is the large-$N$ limit of global $O(N)$ defects~\cite{Turok:1991qq,Kunz:1996ka}, a family that includes textures ($N=4$).
There too the source is quadratic in a Gaussian field, so the correlator is an integral over pairs of modes and needs no simulation.
The difference is again scaling, with the large-$N$ field staying ordered on the scale of the horizon.

\begin{figure*}[t]
\includegraphics[width=\textwidth]{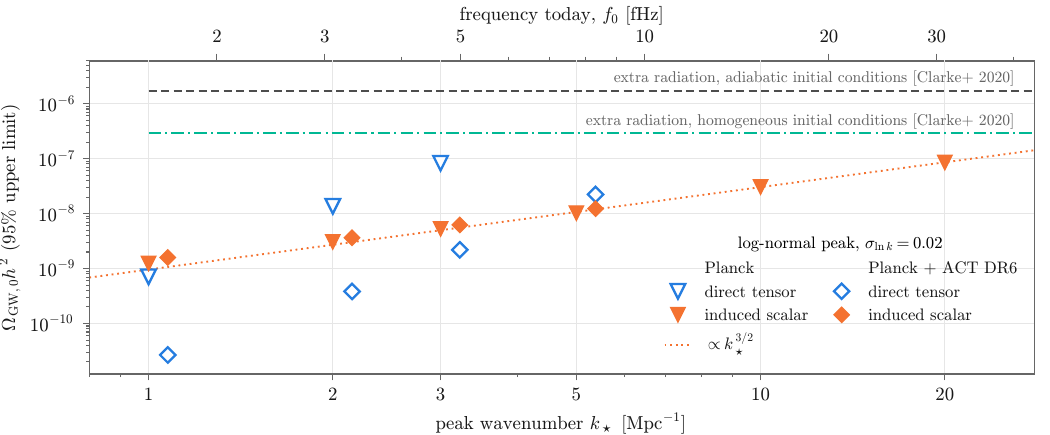}
\caption{Temperature and polarisation constraints on the present-day gravitational-wave
energy density integrated over a primordial log-normal peak of width $\sig=0.02$, from \Planck\
(downward triangles) and from \Planck+\ACT\ (diamonds, drawn slightly to the right of
their wavenumber). Marginalised $95\%$ upper limits from the direct tensor response (open) and
the induced scalar response (filled). Above $3\iMpc$ the limits from \Planck\ alone are for the induced response only; those with \ACT\
 extend to $5\iMpc$. The dotted line indicates the expected high-frequency scaling, $\propto\kst^{3/2}$, normalised
at the \Planck\ point at $10\iMpc$. Horizontal lines: the extra-radiation limits of
Ref.~\cite{Clarke:2020bil} for adiabatic and homogeneous initial conditions.}
\label{fig:limits}
\end{figure*}

The \emph{direct} gravitational wave signal is linear in the tensor power spectrum and the \emph{induced} one is quadratic.
The direct response falls more steeply with wavenumber than the induced one, so the latter can be larger at sufficiently high wavenumbers.
In this Letter we compute both contributions for the same primordial spectra and constrain them with \Planck\ and Atacama Cosmology Telescope (\ACT) temperature and polarisation data.
Our main result is Fig.~\ref{fig:limits}. For a narrow spectrum the direct term sets the limit at $\sim 1\iMpc$ (for \Planck\ alone) and $\sim 4\iMpc$ (for \Planck+\ACT), after which the induced term takes over.
The induced limits extend to $\sim 20\iMpc$ and remain tighter than those from the mean energy density~\cite{Clarke:2020bil}. 

\textit{Scalar source from pairs of gravitational waves.}---We write the metric as
\begin{equation}
ds^2=a^2(\tau)\left[-d\tau^2+(e^{h})_{ij}\,dx^i dx^j\right]\,,
\label{eq:metric}
\end{equation}
where $h_{ij}$ is transverse and traceless and $(e^{h})_{ij}=\delta_{ij}+h_{ij}+\tfrac12h_{ik}h_{kj}+\dots$ (summation is implied over repeated indices).
The exponential has unit determinant, so $a(\tau)$ remains the volume scale factor. 

This form of the metric means that fluids obey the conservation law
$\dot\rho+3\cH(\rho+p)=-\tfrac12\,\dot h_{ij}\,\pi_{ij}$, where $\rho$, $p$, $\pi_{ij}$ are the energy density, pressure and anisotropic stress (the traceless part of the spatial components of the energy-momentum tensor $T^{i}{}_{j}$) respectively.
The conformal Hubble rate is $\cH=\dot a/a$, with overdots denoting derivatives with respect to conformal time.
A perfect fluid has no anisotropic stress, so its continuity equation is unchanged at second order.

At second order, the scalar Einstein equations are the usual linear ones with a source
quadratic in $h_{ij}$,
\begin{equation}
G^{(1)\mu}{}_{\nu}\big[\Phi^{(2)}\big] = 8\pi G\left(T^{(1)\mu}{}_{\nu}\big[\Phi^{(2)}\big] + S^{\mu}{}_{\nu}\right),
\label{eq:second-order}
\end{equation}
where $\Phi^{(2)}$ denotes the second-order scalar perturbations of the metric and fluids,
the superscripts on $G$ and $T$ give the order in their arguments, and
$S^{\mu}{}_{\nu}\equiv-G^{(2)\mu}{}_{\nu}[h,h]/8\pi G$.
For the metric in Eq.~\eqref{eq:metric}, its scalar part is exactly, without the shortwave average, the stress
tensor of minimally coupled massless fields
$h_{ij}$~\cite{Ford:1977dj,Giovannini:2019ioo}, summed over $i$ and $j$,
\begin{equation}
  S_{\mu\nu}=\frac{1}{32\pi G}\Big[\partial_\mu h_{ij}\,\partial_\nu h_{ij}
  -\tfrac12\,\bar g_{\mu\nu}\,\bar g^{\alpha\beta}\,\partial_\alpha h_{ij}\,\partial_\beta h_{ij}\Big]\,,
  \label{eq:canonical}
  \end{equation}
with $\bar g_{\mu\nu}$ the background metric. For the purposes of a Boltzmann code to compute CMB anisotropies, the modifications required are 
the addition of the source term  Eq.~\eqref{eq:canonical}, with $h_{ij}$ damped by free-streaming neutrinos, and
second order corrections to the neutrino equations.  
Since photons are tightly coupled until recombination, after which the tensor modes have sufficiently decayed, second-order photon terms can be neglected.

The source is quadratic in $h_{ij}$, which we take to be Gaussian, unpolarised, statistically isotropic, and independent of the usual curvature perturbation (specified by a power-law spectrum).
The tensor power spectrum $P_T(k)$ is taken to be a log-normal
\begin{equation}
  \begin{aligned}
  \langle h_{ij}h_{ij}\rangle&=\int d\ln k\,P_T(k)\,D^2(k,\tau),\\
  P_T(k)&=\frac{24\,\fgw}{\sqrt{2\pi}\,\sig}\,
  \exp\!\left[-\frac{\ln^2(k/\kst)}{2\sig^2}\right]\,,
  \end{aligned}
  \label{eq:power}
  \end{equation}
where $\kst$ is the peak wavenumber, $\sig$ is the standard deviation in $\ln k$, $\fgw \equiv \int d\ln k\,P_T/24$, and $D(k,\tau)$ is the tensor transfer function. 
In the absence of anisotropic stress, its evolution is given by $\ddot{D} + 2 \cH \dot{D} + k^2 D=0$, with $D(k,\tau)\to1$ as $k\tau\to0$. 

In practice, the anisotropic stress of free-streaming neutrinos damps the waves, reducing
their amplitude by $\sim 20\%$~\cite{Weinberg:2003ur}, which we include in $D$.
Without this damping, $\fgw$ would be the ratio of the gravitational wave to radiation
energy densities once the modes are inside the horizon during radiation domination.

Since $h_{ij}$ is Gaussian, the unequal-time correlator of the source at scalar wavevector
$\vq$ is an integral over pairs of tensor modes with $\vk_1+\vk_2=\vq$, with a factor
$P_T(k_1)P_T(k_2)$ for each pair [Eq.~\eqref{eq:uetc} of Appendix~C].
The time dependence of a pair is set by products of $D_n\equiv D(k_n,\tau)$ and their
derivatives. Inside the horizon $D_n\simeq C_n\cos(k_n\tau+\varphi_n)/a$, where $C_n$ and $\varphi_n$ are fixed by horizon entry, and the product of two modes
  has a slow and a fast part ($\varphi_\pm=\varphi_1\pm\varphi_2$)
  \begin{equation}
    \begin{aligned}
    D_1D_2\simeq\frac{C_1C_2}{2a^2}\Big\{&\underbrace{\cos[(k_1-k_2)\tau+\varphi_-]}_{\rm slow}\\
    +&\underbrace{\cos[(k_1+k_2)\tau+\varphi_+]}_{\rm fast}\Big\}.
    \end{aligned}
    \label{eq:slow}
    \end{equation}
The triangle condition requires $|k_1-k_2|\le q \le k_1 + k_2$, so the slow part varies at a rate comparable to or below the acoustic frequency of the photon--baryon fluid, $\sim q/\sqrt{3}$, and can act as an efficient driving term.
The fast part varies at a rate of $\sim 2 \kst \gg q$ and its effect averages out.

For a monochromatic spectrum $k_1=k_2=\kst$, so for free waves every pair at a given $q$ has
the same time history and, in the language of defects, the source is fully coherent.
The second-order neutrino corrections split this into two histories, one for each
polarisation pair.
A finite width $\sig$ adds pairs with $0<|k_1-k_2|\le q$, whose slow parts dephase after a time
$\sim1/|k_1-k_2|$, and the source decoheres in the sense of Ref.~\cite{Albrecht:1995bg}.
The typical $|k_1-k_2|$ is $\sim\sig\kst$, so this becomes important once $\sig\kst\gtrsim q$.

\textit{CMB Spectra.}---The CMB power spectrum is given by the standard $\Lambda{\rm CDM}$ term, the direct first-order term, and the induced second-order term
\begin{equation}
  C_\ell=C_\ell^{\Lambda{\rm CDM}}+\fgw\,T^{(1)}_\ell+\fgw^2\,\TS\,,
  \label{eq:model}
  \end{equation}
  with templates given by
  \begin{equation}
  \begin{aligned}
  \fgw\,T^{(1)}_\ell&=\int d\ln k\,P_T(k)\,\mathcal T^{(1)}_\ell(k)\,,\\
  \fgw^2\,\TS&=\int d\ln k_1\,d\ln k_2\,P_T(k_1)P_T(k_2)\,\mathcal K_\ell(k_1,k_2)\,.
  \end{aligned}
  \label{eq:templates}
  \end{equation}
  Here $\mathcal T^{(1)}_\ell$ is the squared transfer function of a tensor mode and $\mathcal K_\ell$ is the
  response to a single pair of waves [defined in Eq.~\eqref{eq:kernel} of Appendix~C]. 
  Since $h_{ij}$ is Gaussian, pairs are uncorrelated and their powers add. For the same reason,
and because $h_{ij}$ is independent of the curvature perturbation, there are no cross-terms in Eq.~\eqref{eq:model}.
  
We compute the induced spectra in  CAMBactive~\cite{Avgoustidis:2026ruy}, a fork of CAMB~\cite{Lewis:1999bs} for active sources.  
For cosmic strings it takes the eigenvectors of the unequal-time correlator~\cite{Charnock:2016nzm}. 
Here each pair is already a coherent mode, so we supply the energy density and anisotropic stress of the pairs directly.
The same pairs also source vector and tensor perturbations, which are uncorrelated with the
scalars and only add power. For $\sig=0.02$ the tensor part adds less than $2\%$ to the induced TT
and EE spectra at $\ell=800$--$2900$, typically $0.4\%$, and the vector part less than $0.02\%$.
Including them would tighten our limits by less than $1\%$, so we leave them out.
The direct spectra are from an independent solver written for this work, as the tensor spectra of CAMB do not converge at these wavenumbers. 
We also compute the TE and EE spectra, each with its own templates.

As a check, the same solver also reproduces the induced temperature spectra of CAMBactive to better
than $0.5\%$ for $30\le\ell\le2500$ and $\kst=1$--$3\iMpc$. Its direct spectra agree with CAMB to $\sim1\%$ for a scale-invariant tensor spectrum, where
CAMB converges.

\begin{figure}[t]
    \includegraphics[width=\columnwidth]{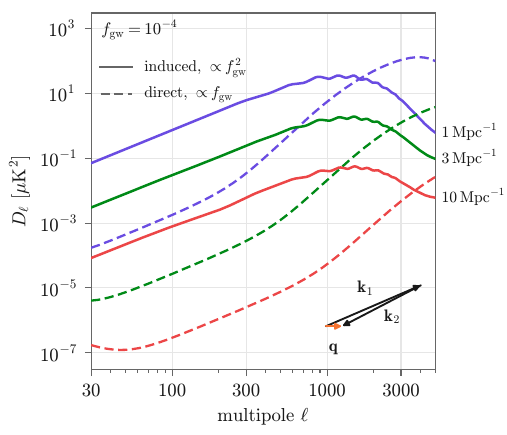}
    \caption{Direct tensor and induced scalar contributions to the lensed CMB temperature power
    spectrum, the power each adds to $\Lambda$CDM, for log-normal tensor peaks of equal integrated power,
    $\fgw=10^{-4}$. Dashed curves scale linearly with $\fgw$ and solid curves quadratically. The
    induced curves include the lensing of the CMB by the matter perturbations that the waves
    induce. The inset illustrates how two nearly opposite tensor modes source a scalar perturbation
with a much longer wavelength (about 40 times longer for $\kst=3\iMpc$ and $\ell=1000$).}
    \label{fig:spectra}
    \end{figure}

In Fig.~\ref{fig:spectra} we show the direct and induced temperature spectra for $\fgw=10^{-4}$, $\sig=0.02$ and $\kst=1$, $3$ and $10\iMpc$.
These are lensed, including the lensing by the matter perturbations that the waves induce.
The induced spectrum exceeds the direct one at multipole $\ell$ when $\fgw>T^{(1)}_\ell/\TS$, which for this amplitude holds below $\ell\simeq1600$, $2600$ and $3700$ respectively.

As $\kst$ increases at fixed $\ell$, the direct spectrum falls more rapidly than the induced
one. 
For $\kst\tau_0\gg\ell$, where $\tau_0$ is the conformal time today, a tensor mode contributes
at multipole $\ell$ only if it travels at a small angle $\theta\simeq\ell/\kst\tau_0$ to the
line of sight. The strain is transverse to the wave, so its component along the photon path,
which is what redshifts the photons, is smaller by $\sin^2\theta\simeq(\ell/\kst\tau_0)^2$.
The induced scalars have much smaller wavenumbers, $q\sim\ell/\tau_0$, and project to the same
$\ell$ without this suppression.
Their power falls with $\kst$ for a different reason. The energy density of the waves varies
on scales $\sim1/\kst$, and a scalar mode responds only to its average over a region of size
$\sim1/q$. At fixed $\fgw$, a larger $\kst$ puts more independent fluctuations in that region,
and the average varies less.

\textit{Dependence on spectral width.}---Two modes can drive a scalar of wavenumber $q$ only if $|k_1-k_2|\le q$. For a narrow
log-normal, $k_1-k_2$ has a standard deviation $\sqrt2\,\sig\kst$, so the fraction of pairs
that contribute is
\begin{equation}
  {\rm Prob}\big(|k_1-k_2|\le q\big)\simeq{\rm erf}\!\left(\frac{q}{2\,\sig\kst}\right).
  \label{eq:erf}
\end{equation}
Pairs that meet this condition but have $k_1\neq k_2$ give a source that oscillates in time at the rate $|k_1-k_2|$, and drive the fluid less effectively than those with $k_1=k_2$.

\begin{figure}[t]
\includegraphics[width=\columnwidth]{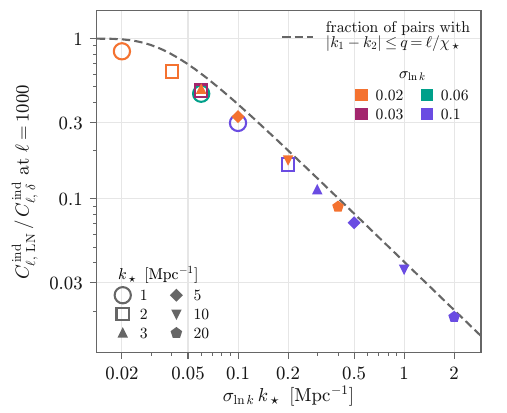}
\caption{Finite width reduces the induced scalar response by limiting the pairs that can
source a given scalar wavenumber. Points: the induced temperature power at
$\ell=1000$ of a log-normal over the monochromatic result at equal integrated tensor power and
the same neutrino treatment, against $\sig\kst$, for $\sig=0.02$--$0.1$; marker shape gives the
peak wavenumber and colour the width, with markers nested where spreads coincide. The dashed
curve is the pair fraction, Eq.~\eqref{eq:erf}, at $q=\ell/\chi_\star$, with $\chi_\star\simeq13.9\,$Gpc the
comoving distance to last scattering.}
\label{fig:width}
\end{figure}

Fig.~\ref{fig:width} shows the induced power of a log-normal spectrum relative to the
monochromatic case, for various $\sig$ and $\kst$. We take $\ell=1000$, on the broad peak
of the induced spectrum (Fig.~\ref{fig:spectra}), which corresponds to
$q\simeq\qThousand\iMpc$.
Since the powers of uncorrelated pairs add, the ratio follows Eq.~\eqref{eq:erf} to about $25\%$, and
depends on $\sig$ and $\kst$ almost entirely through their product. It lies slightly below
Eq.~\eqref{eq:erf} because the oscillating pairs drive the fluid less effectively, which is
partly offset by contributions from higher $q$, for which a larger fraction of pairs satisfy the triangle condition.

For $\sig\kst\gg q$ the fraction in Eq.~\eqref{eq:erf} falls as $1/(\sig\kst)$. The
monochromatic power falls approximately as $\kst^{-2}$, so at fixed $\fgw$ the induced power
scales as $\kst^{-3}\sig^{-1}$, and the limit on $\fgw$ as $\sig^{1/2}\kst^{3/2}$. This is the
dotted line in Fig.~\ref{fig:limits}, which the induced limits follow closely for
$\kst\gtrsim3\iMpc$.

\textit{Constraints.}---We consider two data combinations. The first is \Planck\ alone: the 2018
low-$\ell$ temperature and polarisation likelihoods~\cite{Planck:2019nip}, with the NPIPE CamSpec
TT, TE and EE likelihood at high $\ell$~\cite{Rosenberg:2022sdy}. The second is the combined
\Planck+\ACT\ likelihood~\citep{AtacamaCosmologyTelescope:2025blo,AtacamaCosmologyTelescope:2025nti}.
This consists of \Planck\ lite at $\ell<1000$ in TT and $\ell<600$ in TE and EE, the
\textsc{Commander} low-$\ell$ TT and \textsc{SRoll2} low-$\ell$ EE
likelihoods~\citep{Pagano:2019tci}, and the \ACT\ DR6 CMB-only bandpowers with the recommended
calibration priors. We use the \ACT\ data at $600\le\ell\le3000$. At higher $\ell$ the kinetic
Sunyaev--Zel'dovich effect, which has the same frequency spectrum as the CMB, is degenerate with
our signal, and the lensing by the induced matter perturbations becomes sensitive to nonlinear
growth.

We sample the parameters with the MCMC sampler of \textsc{Cobaya}~\citep{Torrado:2020dgo},
assuming a spatially flat cosmology. We adopt flat priors on the six base $\Lambda$CDM
parameters and on $\fgw\ge0$. We also vary the calibration and, for \Planck\ alone, foreground
parameters of the likelihoods. Our primary runs have $\sig=0.02$, with the direct term alone,
the induced term alone, and both. For \Planck+\ACT\ we run all three at $\kst=1$, 2, 3 and
$5\iMpc$. For \Planck\ alone we run all three at 1, 2 and $3\iMpc$, and the induced term alone
also at 5, 10 and $20\iMpc$. Further \Planck\ runs at $\sig=0.1$ and $0.5$ test the scaling with width. The
templates are computed in advance at a fiducial cosmology and held fixed, which substantially
speeds up the MCMC. The data determine the parameters that set their shape to about a per cent,
so this approximation should have little effect on the limits. All chains reach a Gelman--Rubin $R-1<0.03$, with Monte Carlo errors on the limits below $5\%$.

Figure~\ref{fig:limits} shows $95\%$ upper limits on the present-day gravitational-wave energy
density, which is obtained from $\fgw$ by
\begin{equation}
  \Omega_{\rm GW,0}h^2=A_\nu^2\,\Omega_{\rm r}h^2\,\fgw\simeq2.7\times10^{-5}\,\fgw\,,
  \label{eq:omega}
\end{equation}
where $\Omega_{\rm r}h^2=4.18\times10^{-5}$ is the present radiation density, including
neutrinos treated as massless, and $A_\nu\simeq0.80$ is the reduction in the wave amplitude due to neutrino
damping.

With \Planck\ alone (triangles in Fig.~\ref{fig:limits}), the direct
limit weakens by a factor of $\firstWeakening$ between 1 and $3\iMpc$, and the induced limit by
only about 4. They cross between 1 and $2\iMpc$, and by $3\iMpc$ the induced limit is
$\firstOverInducedThree$ times tighter. The induced limits remain below those from extra
radiation to $20\iMpc$, where they are still 3.4 times tighter than the stronger of these, for homogeneous initial
conditions.
Increasing the width to $\sig=0.1$ weakens the induced limits by factors of
$\wideInducedLow$--$\wideInducedHigh$, close to the $\sqrt5$ expected from the $\sig^{1/2}$
scaling at high $\kst$, and tightens the direct limits by about $10\%$. For a broad peak, $\sig=0.5$, the induced limits at 10 and $20\iMpc$ are
$\fgw<\halfInducedTen$ and $\halfInducedTwenty$, $\halfOverWideTen$ times those for $\sig=0.1$,
and cross the extra-radiation limit for homogeneous initial conditions at
$\kst\simeq\halfCross\iMpc$.

Adding \ACT\ (diamonds) tightens the direct limits substantially, because the direct signal rises
steeply with $\ell$ relative to the primary CMB, and the crossover moves to $\sim4\iMpc$. The
induced limits instead \emph{weaken} by about $20$--$30\%$, because the data mildly prefer a non-zero
induced signal, at about $2.5\sigma$ ($\Delta\chi^2\simeq6$). This preference is the same at each $\kst$, since the
induced spectra have similar shapes. It comes mostly from the \ACT\ EE spectrum at
$\ell\simeq1500$--$2500$ and is absent with \Planck\ alone. The induced signal adds power at
high $\ell$, as a larger $n_s$ does, so the two are partly degenerate.

With both terms, the \Planck+\ACT\ limit follows the direct term at 1 and $2\iMpc$ and the
induced term at $5\iMpc$ (Table~\ref{tab:limits}). At $3\iMpc$, near the crossover, it is
$\fgw<1.9\times10^{-4}$, 2.3 times weaker than from the direct term alone: the data disfavour
the direct shape at $1.4\sigma$ and favour the induced one, so a fit with only the direct term
gives too tight a limit.

\textit{Discussion.}---In this Letter we have shown that the reach of the CMB to short tensor
wavelengths is not set by the direct anisotropy alone. Pairs of waves with nearly opposite
wavevectors drive scalar perturbations on much larger scales, and for narrow spectra these
induced anisotropies extend the constraints from the few $\iMpc$ reached by the direct term
to $\kst\sim20\iMpc$, or frequencies of
$\sim30\,$fHz. 

Previous limits on $\Omega_{\rm GW,0}h^2$ treated the waves as an extra-radiation
component~\cite{Clarke:2020bil}, and so depend only on their total energy. Here the limits also
depend on how that energy is distributed in wavenumber. The induced limits are tightest for
narrow spectra, and weaken as $\sig^{1/2}\kst^{3/2}$ once $\sig\kst\gg q$. With $\sig=0.5$, they remain below the extra-radiation bound for homogeneous initial
conditions up to $\kst\sim15$--$20\iMpc$. Our constraints are therefore most relevant to models
that produce a peaked spectrum.

Peaked tensor spectra can arise when waves are produced by a process active for a limited time
during inflation, such as a rolling axion coupled to gauge
fields~\cite{Namba:2015gja,Dimastrogiovanni:2016fuu}, resonant
amplification~\cite{Cai:2021yvq,Fu:2020tlw}, or a phase transition~\cite{An:2020fff}. Our limits
apply to large enhancements: at $3\iMpc$ the integrated tensor power is bounded at
$\int d\ln k\,P_T\lesssim5\times10^{-3}$, nearly eight orders of magnitude above the vacuum power per $e$-fold allowed at CMB scales,
$rA_s<8\times10^{-11}$~\cite{BICEP:2021xfz}.
Such models must also keep the accompanying curvature perturbations small. Several of them
predict chiral or non-Gaussian waves, which would change the induced signal. 

Our calculation does not include every contribution at this order. The direct anisotropy also
correlates with the tensor response at third order, which is quadratic in the tensor power like
the induced term and can have either sign. We expect this to change the direct spectrum by
about a per cent or less where the direct term sets the limit, but have not computed it. 
The templates also leave out the mean energy density of the waves and the energy they transfer
to the free-streaming neutrinos, together equivalent to $\Delta N_{\rm eff}\simeq9.7\,\fgw$ extra
neutrino species, about half from each,
which is at most $0.03$ at the limits of
Fig.~\ref{fig:limits}. It lowers the damping tail where the gravitational-wave signal raises it,
so including it would weaken these limits, by an estimated $9\%$ at most.
Our results apply to primordial waves; those produced later, inside the horizon, also generate
white noise in the density~\cite{Barenboim:2026nra} and need a separate treatment. Future
small-scale CMB data will test the mild preference we find for an induced signal. They will
improve the direct limits faster, since the direct signal is linear in $\fgw$ and the induced
one quadratic, moving the crossover to higher wavenumbers. Together with spectral
distortions~\cite{Kite:2020uix}, the CMB can probe not only the energy density of fHz
gravitational waves, but also how it is distributed in wavenumber, opening up a new way of constraining models of the early Universe.

\textit{Acknowledgments.}---The work of AA, EJC and AM was supported by STFC Consolidated Grants [Grant Nos. ST/X000672/1 and ST/C004235/1]. 
JR was supported by an STFC studentship [Grant No.\ ST/Y509437/1].

\textit{AI Disclosure.}---We acknowledge the help of Claude Fable 5.2 through Claude Code in developing the computational code, 
assisting with derivations, performing literature searches and running analysis. The authors directed this work and wrote the final manuscript.
Analytic and numerical results have been checked independently by human researchers and the authors take full responsibility for the results. 

\bibliography{letter}


\twocolumngrid

\head{Appendix A: The scalar source} 
\medskip

We expand the tensor field as
\begin{equation}
h_{ij}=\int\!\frac{d^3k}{(2\pi)^3}\sum_\lambda e_{ij}(\hat\vk,\lambda)\,A_\lambda(\vk)\,D(k,\tau)\,
e^{i\vk\cdot\vx}\,,
\label{eq:modes}
\end{equation}
with $\lambda=+,\times$ the two linear polarisations and tensors normalised to $e_{ij}e^*_{ij}=2$.
The primordial amplitudes $A_\lambda(\vk)$ are Gaussian, with 
\begin{equation}
  \langle A_\lambda(\vk)\,A^*_{\lambda'}(\vk')\rangle
  =(2\pi)^3\,\delta^{(3)}(\vk-\vk')\,\delta_{\lambda\lambda'}\,
  \frac{2\pi^2}{k^3}\,\frac{P_T(k)}{4}\,,
\end{equation}
where the factor of $1/4$ follows from Eq.~\eqref{eq:power} with two polarisations.

In the fluid variables of Ref.~\cite{Ma:1995ey}, the scalar components of the source $S^\mu{}_\nu$ are
\begin{equation}
\begin{aligned}
  S_\rho&\equiv\rho_s=-S^0{}_0\,,\\
  S_\theta&\equiv(\rho+p)\theta_s=i\,q^i S^0{}_i\,,\\
  S_\sigma&\equiv(\rho+p)\sigma_s=-\big(\hat q_i\hat q_j-\tfrac13\delta_{ij}\big)S^i{}_j\,,
  \end{aligned}
  \label{eq:fluid}
  \end{equation}
  where $\hat q_i = q_i / q$ is a unit vector. The $\vq=0$ component of $S_\rho$ is the mean energy density of the waves, the extra radiation
of Ref.~\cite{Clarke:2020bil}, and belongs to the background. The components at $\vq\neq0$ are
its fluctuations, and these source the perturbations.
  
At wavevector $\vq$, each $S_a$ ($a=\rho,\theta,\sigma$) is a sum over pairs with $\vk_2=\vq-\vk_1$,
\begin{equation}
S_a=\frac{1}{64\pi Ga^2}\!\int\!\!\frac{d^3k_1}{(2\pi)^3}\sum_{\lambda\lambda'}
A_\lambda(\vk_1)A_{\lambda'}(\vk_2)\,E_{\lambda\lambda'}\,K_a\,,
\label{eq:source}
\end{equation}
where $E_{\lambda\lambda'}=e_{ij}(\hat\vk_1,\lambda)e_{ij}(\hat\vk_2,\lambda')$ and, with
$D_n=D(k_n,\tau)$, the kernels are
\begin{equation}
\begin{aligned}
K_\rho&=\dot D_1\dot D_2-\vk_1\!\cdot\!\vk_2\,D_1D_2,\\
K_\theta&=\dot D_1D_2\,\vq\!\cdot\!\vk_2+D_1\dot D_2\,\vq\!\cdot\!\vk_1,\\
K_\sigma&=2D_1D_2\big[(\hat\vq\!\cdot\!\vk_1)(\hat\vq\!\cdot\!\vk_2)-\tfrac13\vk_1\!\cdot\!\vk_2\big].
\end{aligned}
\label{eq:kernels}
\end{equation}

For freely propagating tensor modes the source is conserved on the background,
$\bar\nabla_\mu S^\mu{}_\nu=0$. With the factor $1/a^2$ of Eq.~\eqref{eq:source} taken out,
the continuity and Euler equations of each pair are
\begin{equation}
\begin{aligned}
\dot K_\rho+\cH(K_\rho+3K_p)+K_\theta&=0\,,\\
\dot K_\theta+2\cH K_\theta-q^2(K_p-K_\sigma)&=0\,,
\end{aligned}
\label{eq:conservation}
\end{equation}
where $K_p=\dot D_1\dot D_2+\tfrac13\vk_1\!\cdot\!\vk_2\,D_1D_2$ is the kernel of the pressure
$p_s=S^i{}_i/3$.

 Equation~\eqref{eq:kernels} describes the stress-energy of
the tensor modes only. The waves also perturb the neutrinos at second order, which adds a further term to
each kernel (Appendix B).

\head{Appendix B: Second-order neutrinos and photons}
\medskip

Neutrino damping adds a term $s$ to the mode equation, $\ddot D+2\cH\dot D+k^2D=s$, so the
stress-energy of the waves is no longer conserved by itself. For each pair, the right-hand sides of Eq.~\eqref{eq:conservation} become
\begin{equation}
R_\rho=s_1\dot D_2+s_2\dot D_1,\quad
R_\theta=s_1D_2\,\vq\!\cdot\!\vk_2+s_2D_1\,\vq\!\cdot\!\vk_1 ,
\label{eq:residuals}
\end{equation}
where $s_n$ is the damping term of mode $k_n$. 
The waves do work on the neutrinos at the rate
$-R_\rho$, so the second-order response of the neutrinos has to be included to conserve the total energy-momentum tensor of the source plus neutrinos.

We describe the neutrinos by their brightness $B(\vx,\vn,\tau)$, the distribution function
integrated over comoving momentum $p$ with weight $p^3$ and normalised to 1 in the background, with $\vn$ the
direction of motion in the local orthonormal frame. The coordinate velocity is $dx^i/d\tau=(e^{-h/2})_{ij}n_j$. Along a neutrino path
$d\ln p/d\tau=-\tfrac12n_in_j\dot h_{ij}$ exactly to second order, so the collisionless Boltzmann equation~\cite{Pitrou:2008hy,Mangilli:2008bw} is
\begin{equation}
\dot B+(e^{-h/2})_{ij}\,n_j\,\partial_iB+\dot n_i\,\frac{\partial B}{\partial n_i}
=-2\,n_in_j\dot h_{ij}\,B\,,
\label{eq:transport}
\end{equation}
with $\partial_i\equiv\partial/\partial x^i$.
At first order the quadrupole of $B$ is the neutrino anisotropic stress, which gives the damping term $s$~\cite{Weinberg:2003ur}.

At second order the waves act on neutrinos that they have already perturbed. Each wave of a
pair redshifts, displaces and deflects the neutrinos that carry the first-order imprint of the
other, which produces a perturbation at the sum of their wavevectors, $\vq$. For a pair of unit amplitude we write it as $B_{12}(\vn,\tau)$. 
Its angular moments are the
energy density, momentum density and anisotropic stress that the neutrinos gain from the pair,
and they add to the kernels,
\begin{multline}
\{K_\rho,K_\theta,K_\sigma\}\to\{K_\rho,K_\theta,K_\sigma\}\\
+\frac{24H_0^2\Omega_\nu}{E\,a^2}\Big\{\langle B_{12}\rangle,\,q\langle i\mu B_{12}\rangle,\,
\big\langle(\tfrac13-\mu^2)B_{12}\big\rangle\Big\},
\label{eq:nu-kernels}
\end{multline}
where $\mu=\vn\cdot\hat\vq$, $\langle\ \rangle$ is the average over directions and $E$ is the
$E_{\lambda\lambda'}$ of the pair. The neutrino contributions to the kernels in Eq.~\eqref{eq:nu-kernels} 
satisfy Eq.~\eqref{eq:conservation} with right-hand sides $-R_\rho$ and $-R_\theta$, respectively, so that the combined source is conserved.
As a check, the redundant Einstein equation that our independent solver does not use  holds to $4\times10^{-5}$
with this term while the neutrino stress acts, but fails by $0.4$ to $1$ without it.

The scalar perturbations start at zero, with the waves frozen outside the horizon.
Including the neutrino term also preserves a cancellation on large scales.
For $q\ll\kst$, the curvature
due to the gradient energy of the frozen waves is cancelled as they enter the horizon and
redshift, leaving an induced curvature with power $\propto q^3$. There is therefore none of the
white noise in the density that arises for waves produced inside the
horizon~\cite{Barenboim:2026nra}.

For the photons we neglect the terms quadratic in $h_{ij}$ in the Boltzmann equation. Before recombination, scattering leaves
only the energy and momentum that the photon stress takes from the waves, $\photonLossTwo\%$ and
$\photonLossThree\%$ of their energy at 2 and $3\iMpc$. Giving these to the photon--baryon fluid
changes the monochromatic induced spectrum by at most $\photonHeatWorst\%$ for
$30\le\ell\le2500$. 

\head{Appendix C: Pair integral, checks and limits}
\medskip
From Eq.~\eqref{eq:source} and Gaussian statistics, the unequal-time correlator of the source is
\begin{multline}
\frac{q^3}{2\pi^2}\big\langle S_a(\vq,\tau)\,S^*_b(\vq,\tau')\big\rangle'=\frac{q^2}{16}\!\int\!dk_+\!\int_0^{q}\!\!dk_-\\
\times\frac{P_T(k_1)P_T(k_2)}{k_1^2k_2^2}\sum_{p}E_p^2\,\mathcal S^p_a(\tau)\,\mathcal S^p_b(\tau')\,,
\label{eq:uetc}
\end{multline}
where the prime drops the delta function, $k_\pm=k_1\pm k_2$, and $p$ labels the polarisation
pair. $\mathcal S^p_a=K_a/(64\pi Ga^2)$ is the source of one pair per unit $E_p$, with the
neutrino term of Eq.~\eqref{eq:nu-kernels} included in $K_a$. For linear polarisations with axes
in and across the plane of $\vk_1$ and $\vk_2$, the mixed pairs vanish by reflection in that
plane. The other two have $E_{++}=1+x^2$ and $E_{\times\times}=2x$, with $x$ the cosine of the
angle between $\vk_1$ and $\vk_2$.

Each pair adds to the CMB spectrum independently. If $\Theta_{\ell,p}(q;k_1,k_2)$ is its
temperature transfer function per unit $E_p$, from the line-of-sight
integral~\cite{Seljak:1996is}, the kernel of the induced term in Eq.~\eqref{eq:templates} is
\begin{equation}
\mathcal K_\ell(k_1,k_2)=\frac{\pi}{4\,k_1k_2}\int_{|k_1-k_2|}^{k_1+k_2}\!d\ln q\;q^2
\sum_pE_p^2\,\Theta_{\ell,p}^2\,,
\label{eq:kernel}
\end{equation}
and the TE and EE spectra follow in the same way. For free waves, $\Theta_{\ell,p}$ is the same for
both polarisation pairs. The neutrino term makes them differ, and averaging the two sources before
squaring would lose $7\%$ to $13\%$ of the monochromatic spectrum at 2 and $3\iMpc$.

In CAMBactive we evaluate the $k_-$ integral with 24 Gauss--Legendre nodes in $k_-/q$ for each
polarisation pair. The $k_+$ integral gives the weight of each node, and the kernels are evaluated
at the weighted mean of $\ln k_+$. Products of the mode functions are exact up to $k\tau\simeq60$
and averaged over the fast oscillation afterwards. We varied these choices, the time steps and the
source wavenumbers one at a time at $3\iMpc$. The TT spectrum changes by at most $\caConvTT\%$ for
$30\le\ell\le2500$, and EE by at most $\caConvEE\%$ for $\ell\ge100$ and $\caConvEELow\%$ below.

The induced templates for \Planck\ alone extend to $\ell=2600$ and are unlensed. We estimate that
lensing would weaken the induced limits by about $1\%$ at $1\iMpc$ and $3\%$ at $10\iMpc$. Those for
\Planck+\ACT\ are computed to $\ell=7000$ (5000 at $1\iMpc$) and lensed, and include the lensing of
the CMB by the induced matter perturbations in linear theory. Before lensing, the two sets agree to
$0.12\%$ for $30\le\ell\le2500$. The direct templates are from the tensor hierarchy of our
independent solver, with the neutrino stress included. For \Planck+\ACT\ they are computed to
$\ell=7500$ and lensed.

The independent solver integrates the synchronous-gauge equations of Ref.~\cite{Ma:1995ey} with
the source added. It reproduces the adiabatic temperature spectrum of CAMB to $0.3\%$ for
$120\le\ell\le2500$. For the induced spectra it uses fixed cells in $k_-$ and five nodes in $k_+$, so
it also tests the pair integral in Eq.~\eqref{eq:uetc}. Table~\ref{tab:limits} lists the limits from both data combinations.

\begin{table}[b]
\caption{$95\%$ upper limits on $\fgw$, in units of $10^{-5}$, for a log-normal of width
$\sig=0.02$, from the direct term alone, the induced term alone and both.}
\label{tab:limits}
\begin{ruledtabular}
\begin{tabular}{ccccccc}
 & \multicolumn{3}{c}{\Planck} & \multicolumn{3}{c}{\Planck+\ACT} \\
$\kst$ [Mpc$^{-1}$] & direct & induced & both & direct & induced & both \\
\hline
1 & $\tabPFirstOne$ & $\tabPInducedOne$ & $\tabPBothOne$ & $\tabAFirstOne$ & $\tabAInducedOne$ & $\tabABothOne$ \\
2 & $\tabPFirstTwo$ & $\tabPInducedTwo$ & $\tabPBothTwo$ & $\tabAFirstTwo$ & $\tabAInducedTwo$ & $\tabABothTwo$ \\
3 & $\tabPFirstThree$ & $\tabPInducedThree$ & $\tabPBothThree$ & $\tabAFirstThree$ & $\tabAInducedThree$ & $\tabABothThree$ \\
5 & --- & $\tabPInducedFive$ & --- & $\tabAFirstFive$ & $\tabAInducedFive$ & $\tabABothFive$ \\
10 & --- & $\tabPInducedTen$ & --- & --- & --- & --- \\
20 & --- & $\tabPInducedTwenty$ & --- & --- & --- & --- \\
\end{tabular}
\end{ruledtabular}
\end{table}

\end{document}

%% file: numbers.tex
\newif\ifprovisional
\provisionalfalse
\newif\ifinducedleads
\inducedleadstrue
\newif\ifcorrectedcambactive
\correctedcambactivetrue
\newif\ifphotonheat
\photonheattrue
\newif\ifcorrecteddelta
\correcteddeltatrue
\newcommand{\tabPFirstOne}{2.6}   
\newcommand{\tabPFirstTwo}{50}   
\newcommand{\tabPFirstThree}{300}   
\newcommand{\tabPInducedOne}{4.6}   
\newcommand{\tabPInducedTwo}{11}   
\newcommand{\tabPInducedThree}{19}   
\newcommand{\tabPInducedFive}{38}   
\newcommand{\tabPInducedTen}{110}   
\newcommand{\tabPInducedTwenty}{310}   
\newcommand{\tabPBothOne}{2.5}   
\newcommand{\tabPBothTwo}{12}   
\newcommand{\tabPBothThree}{20}   
\newcommand{\tabAFirstOne}{0.099}   
\newcommand{\tabAFirstTwo}{1.4}   
\newcommand{\tabAFirstThree}{8.1}   
\newcommand{\tabAFirstFive}{83}   
\newcommand{\tabAInducedOne}{5.9}   
\newcommand{\tabAInducedTwo}{13}   
\newcommand{\tabAInducedThree}{23}   
\newcommand{\tabAInducedFive}{45}   
\newcommand{\tabABothOne}{0.10}   
\newcommand{\tabABothTwo}{1.5}   
\newcommand{\tabABothThree}{19}   
\newcommand{\tabABothFive}{46}   
\newcommand{\firstOverInducedThree}{16}   
\newcommand{\firstWeakening}{120}   

\newcommand{\wideInducedLow}{1.6}
\newcommand{\wideInducedHigh}{2.2}   
\newcommand{\halfInducedTen}{\ensuremath{4.2\times10^{-3}}}   
\newcommand{\halfOverWideTen}{1.7}   
\newcommand{\halfInducedTwenty}{\ensuremath{1.1\times10^{-2}}}   
\newcommand{\halfCross}{19}   

\newcommand{\qThousand}{0.07}   

\newcommand{\caConvTT}{0.09}   
\newcommand{\caConvEE}{0.1}   
\newcommand{\caConvEELow}{0.9}   
\newcommand{\photonLossTwo}{0.18}   
\newcommand{\photonLossThree}{0.16}   
\newcommand{\photonHeatWorst}{0.08}   

%% file: letter.bib
@article{Namikawa:2019tax,
    author = "Namikawa, Toshiya and Saga, Shohei and Yamauchi, Daisuke and Taruya, Atsushi",
    title = "{CMB Constraints on the Stochastic Gravitational-Wave Background at Mpc scales}",
    eprint = "1904.02115",
    archivePrefix = "arXiv",
    primaryClass = "astro-ph.CO",
    reportNumber = "YITP-19-20",
    doi = "10.1103/PhysRevD.100.021303",
    journal = "Phys. Rev. D",
    volume = "100",
    number = "2",
    pages = "021303",
    year = "2019"
}

@article{Clarke:2020bil,
    author = "Clarke, Thomas J. and Copeland, Edmund J. and Moss, Adam",
    title = "{Constraints on primordial gravitational waves from the Cosmic Microwave Background}",
    eprint = "2004.11396",
    archivePrefix = "arXiv",
    primaryClass = "astro-ph.CO",
    doi = "10.1088/1475-7516/2020/10/002",
    journal = "JCAP",
    volume = "2020",
    number = "10",
    pages = "002",
    year = "2020"
}

@article{Bari:2021xvf,
    author = "Bari, Pritha and Ricciardone, Angelo and Bartolo, Nicola and Bertacca, Daniele and Matarrese, Sabino",
    title = "{Signatures of Primordial Gravitational Waves on the Large-Scale Structure of the Universe}",
    eprint = "2111.06884",
    archivePrefix = "arXiv",
    primaryClass = "astro-ph.CO",
    doi = "10.1103/PhysRevLett.129.091301",
    journal = "Phys. Rev. Lett.",
    volume = "129",
    number = "9",
    pages = "091301",
    year = "2022"
}

@misc{Barenboim:2026nra,
    author = "Barenboim, Gabriela and Stebbins, Albert",
    title = "{Gravitational Waves as a Source of Large-Scale White Noise: New Constraints}",
    eprint = "2607.27338",
    archivePrefix = "arXiv",
    primaryClass = "astro-ph.CO",
    reportNumber = "FERMILAB-PUB-26-0556-T",
    month = "7",
    year = "2026"
}

@article{Weinberg:2003ur,
    author = "Weinberg, Steven",
    title = "{Damping of tensor modes in cosmology}",
    eprint = "astro-ph/0306304",
    archivePrefix = "arXiv",
    reportNumber = "UTTG-02-03",
    doi = "10.1103/PhysRevD.69.023503",
    journal = "Phys. Rev. D",
    volume = "69",
    pages = "023503",
    year = "2004"
}

@article{Pen:1997ae,
    author = "Pen, Ue-Li and Seljak, Uros and Turok, Neil",
    title = "{Power spectra in global defect theories of cosmic structure formation}",
    eprint = "astro-ph/9704165",
    archivePrefix = "arXiv",
    doi = "10.1103/PhysRevLett.79.1611",
    journal = "Phys. Rev. Lett.",
    volume = "79",
    pages = "1611--1614",
    year = "1997"
}

@article{Durrer:2001cg,
    author = "Durrer, R. and Kunz, M. and Melchiorri, A.",
    title = "{Cosmic structure formation with topological defects}",
    eprint = "astro-ph/0110348",
    archivePrefix = "arXiv",
    doi = "10.1016/S0370-1573(02)00014-5",
    journal = "Phys. Rept.",
    volume = "364",
    pages = "1--81",
    year = "2002"
}

@article{Albrecht:1995bg,
    author = "Albrecht, Andreas and Coulson, David and Ferreira, Pedro and Magueijo, Joao",
    title = "{Causality and the microwave background}",
    eprint = "astro-ph/9505030",
    archivePrefix = "arXiv",
    reportNumber = "IMPERIAL-TP-94-95-30, UPR-0657-T, MRAO-1846, DAMTP-95-21",
    doi = "10.1103/PhysRevLett.76.1413",
    journal = "Phys. Rev. Lett.",
    volume = "76",
    pages = "1413--1416",
    year = "1996"
}

@article{Avgoustidis:2026ruy,
    author = "Avgoustidis, Anastasios and Copeland, Edmund J. and Moss, Adam and Raidal, Juhan",
    title = "{CMB anisotropies from cosmic strings and superstrings in light of ACT DR6}",
    eprint = "2602.18272",
    archivePrefix = "arXiv",
    primaryClass = "astro-ph.CO",
    doi = "10.1103/hkmh-m7s8",
    journal = "Phys. Rev. D",
    volume = "114",
    number = "10",
    pages = "103540",
    year = "2026"
}

@article{Lewis:1999bs,
    author = "Lewis, Antony and Challinor, Anthony and Lasenby, Anthony",
    title = "{Efficient computation of CMB anisotropies in closed FRW models}",
    eprint = "astro-ph/9911177",
    archivePrefix = "arXiv",
    doi = "10.1086/309179",
    journal = "Astrophys. J.",
    volume = "538",
    pages = "473--476",
    year = "2000"
}

@article{Charnock:2016nzm,
    author = "Charnock, Tom and Avgoustidis, Anastasios and Copeland, Edmund J. and Moss, Adam",
    title = "{CMB constraints on cosmic strings and superstrings}",
    eprint = "1603.01275",
    archivePrefix = "arXiv",
    primaryClass = "astro-ph.CO",
    doi = "10.1103/PhysRevD.93.123503",
    journal = "Phys. Rev. D",
    volume = "93",
    number = "12",
    pages = "123503",
    year = "2016"
}

@article{Planck:2019nip,
    author = "Aghanim, N. and others",
    collaboration = "Planck",
    title = "{Planck 2018 results. V. CMB power spectra and likelihoods}",
    eprint = "1907.12875",
    archivePrefix = "arXiv",
    primaryClass = "astro-ph.CO",
    doi = "10.1051/0004-6361/201936386",
    journal = "Astron. Astrophys.",
    volume = "641",
    pages = "A5",
    year = "2020"
}

@article{Rosenberg:2022sdy,
    author = "Rosenberg, Erik and Gratton, Steven and Efstathiou, George",
    title = "{CMB power spectra and cosmological parameters from Planck PR4 with CamSpec}",
    eprint = "2205.10869",
    archivePrefix = "arXiv",
    primaryClass = "astro-ph.CO",
    doi = "10.1093/mnras/stac2744",
    journal = "Mon. Not. Roy. Astron. Soc.",
    volume = "517",
    number = "3",
    pages = "4620--4636",
    year = "2022"
}

@article{Torrado:2020dgo,
    author = "Torrado, Jesus and Lewis, Antony",
    title = "{Cobaya: Code for Bayesian Analysis of hierarchical physical models}",
    eprint = "2005.05290",
    archivePrefix = "arXiv",
    primaryClass = "astro-ph.IM",
    reportNumber = "TTK-20-15",
    doi = "10.1088/1475-7516/2021/05/057",
    journal = "JCAP",
    volume = "2021",
    number = "05",
    pages = "057",
    year = "2021"
}

@article{Ma:1995ey,
    author = "Ma, Chung-Pei and Bertschinger, Edmund",
    title = "{Cosmological perturbation theory in the synchronous and conformal Newtonian gauges}",
    eprint = "astro-ph/9506072",
    archivePrefix = "arXiv",
    doi = "10.1086/176550",
    journal = "Astrophys. J.",
    volume = "455",
    pages = "7--25",
    year = "1995"
}

@article{Seljak:1996is,
    author = "Seljak, Uros and Zaldarriaga, Matias",
    title = "{A Line of sight integration approach to cosmic microwave background anisotropies}",
    eprint = "astro-ph/9603033",
    archivePrefix = "arXiv",
    doi = "10.1086/177793",
    journal = "Astrophys. J.",
    volume = "469",
    pages = "437--444",
    year = "1996"
}

@article{Planck:2018jri,
    author = "Akrami, Y. and others",
    collaboration = "Planck",
    title = "{Planck 2018 results. X. Constraints on inflation}",
    eprint = "1807.06211",
    archivePrefix = "arXiv",
    primaryClass = "astro-ph.CO",
    doi = "10.1051/0004-6361/201833887",
    journal = "Astron. Astrophys.",
    volume = "641",
    pages = "A10",
    year = "2020"
}

@article{BICEP:2021xfz,
    author = "Ade, P. A. R. and others",
    collaboration = "BICEP, Keck",
    title = "{Improved Constraints on Primordial Gravitational Waves using Planck, WMAP, and BICEP/Keck Observations through the 2018 Observing Season}",
    eprint = "2110.00483",
    archivePrefix = "arXiv",
    primaryClass = "astro-ph.CO",
    doi = "10.1103/PhysRevLett.127.151301",
    journal = "Phys. Rev. Lett.",
    volume = "127",
    number = "15",
    pages = "151301",
    year = "2021"
}

@article{Isaacson:1968hbi,
    author = "Isaacson, Richard A.",
    title = "{Gravitational Radiation in the Limit of High Frequency. I. The Linear Approximation and Geometrical Optics}",
    doi = "10.1103/PhysRev.166.1263",
    journal = "Phys. Rev.",
    volume = "166",
    pages = "1263--1271",
    year = "1968"
}

@article{Isaacson:1968zza,
    author = "Isaacson, Richard A.",
    title = "{Gravitational Radiation in the Limit of High Frequency. II. Nonlinear Terms and the Effective Stress Tensor}",
    doi = "10.1103/PhysRev.166.1272",
    journal = "Phys. Rev.",
    volume = "166",
    pages = "1272--1279",
    year = "1968"
}

@book{Misner:1973prb,
    author = "Misner, Charles W. and Thorne, K. S. and Wheeler, J. A.",
    title = "{Gravitation}",
    isbn = "978-0-7167-0344-0, 978-0-691-17779-3",
    publisher = "W. H. Freeman",
    address = "San Francisco",
    year = "1973"
}

@article{Turok:1991qq,
    author = "Turok, Neil and Spergel, David N.",
    title = "{Scaling solution for cosmological sigma models at large N}",
    reportNumber = "PUPT-90-1238",
    doi = "10.1103/PhysRevLett.66.3093",
    journal = "Phys. Rev. Lett.",
    volume = "66",
    pages = "3093--3096",
    year = "1991"
}

@article{Kunz:1996ka,
    author = "Kunz, Martin and Durrer, Ruth",
    title = "{Microwave background anisotropies induced by global scalar fields: The Large N limit}",
    eprint = "astro-ph/9612202",
    archivePrefix = "arXiv",
    doi = "10.1103/PhysRevD.55.R4516",
    journal = "Phys. Rev. D",
    volume = "55",
    pages = "R4516--R4520",
    year = "1997"
}

@article{AtacamaCosmologyTelescope:2025blo,
    author = "Louis, Thibaut and others",
    collaboration = "Atacama Cosmology Telescope",
    title = "{The Atacama Cosmology Telescope: DR6 power spectra, likelihoods and {\ensuremath{\Lambda}}CDM parameters}",
    eprint = "2503.14452",
    archivePrefix = "arXiv",
    primaryClass = "astro-ph.CO",
    reportNumber = "FERMILAB-PUB-25-0071-PPD",
    doi = "10.1088/1475-7516/2025/11/062",
    journal = "JCAP",
    volume = "2025",
    number = "11",
    pages = "062",
    year = "2025"
}

@article{AtacamaCosmologyTelescope:2025nti,
    author = "Calabrese, Erminia and others",
    collaboration = "Atacama Cosmology Telescope",
    title = "{The Atacama Cosmology Telescope: DR6 constraints on extended cosmological models}",
    eprint = "2503.14454",
    archivePrefix = "arXiv",
    primaryClass = "astro-ph.CO",
    reportNumber = "FERMILAB-PUB-25-0157-PPD",
    doi = "10.1088/1475-7516/2025/11/063",
    journal = "JCAP",
    volume = "2025",
    number = "11",
    pages = "063",
    year = "2025"
}

@article{Pagano:2019tci,
    author = "Pagano, L. and Delouis, J. -M. and Mottet, S. and Puget, J. -L. and Vibert, L.",
    title = "{Reionization optical depth determination from Planck HFI data with ten percent accuracy}",
    eprint = "1908.09856",
    archivePrefix = "arXiv",
    primaryClass = "astro-ph.CO",
    doi = "10.1051/0004-6361/201936630",
    journal = "Astron. Astrophys.",
    volume = "635",
    pages = "A99",
    year = "2020"
}

@article{Dimastrogiovanni:2016fuu,
    author = "Dimastrogiovanni, Emanuela and Fasiello, Matteo and Fujita, Tomohiro",
    title = "{Primordial Gravitational Waves from Axion-Gauge Fields Dynamics}",
    eprint = "1608.04216",
    archivePrefix = "arXiv",
    primaryClass = "astro-ph.CO",
    doi = "10.1088/1475-7516/2017/01/019",
    journal = "JCAP",
    volume = "2017",
    number = "01",
    pages = "019",
    year = "2017"
}

@article{Namba:2015gja,
    author = "Namba, Ryo and Peloso, Marco and Shiraishi, Maresuke and Sorbo, Lorenzo and Unal, Caner",
    title = "{Scale-dependent gravitational waves from a rolling axion}",
    eprint = "1509.07521",
    archivePrefix = "arXiv",
    primaryClass = "astro-ph.CO",
    doi = "10.1088/1475-7516/2016/01/041",
    journal = "JCAP",
    volume = "2016",
    number = "01",
    pages = "041",
    year = "2016"
}

@article{Cai:2021yvq,
    author = "Cai, Yi-Fu and Jiang, Jie and Sasaki, Misao and Vardanyan, Valeri and Zhou, Zihan",
    title = "{Beating the Lyth Bound by Parametric Resonance during Inflation}",
    eprint = "2105.12554",
    archivePrefix = "arXiv",
    primaryClass = "astro-ph.CO",
    reportNumber = "YITP-21-16",
    doi = "10.1103/PhysRevLett.127.251301",
    journal = "Phys. Rev. Lett.",
    volume = "127",
    number = "25",
    pages = "251301",
    year = "2021"
}

@article{Fu:2020tlw,
    author = "Fu, Chengjie and Liu, Jing and Zhu, Tao and Yu, Hongwei and Wu, Puxun",
    title = "{Resonance instability of primordial gravitational waves during inflation in Chern{\textendash}Simons gravity}",
    eprint = "2006.03771",
    archivePrefix = "arXiv",
    primaryClass = "gr-qc",
    doi = "10.1140/epjc/s10052-021-09001-2",
    journal = "Eur. Phys. J. C",
    volume = "81",
    number = "3",
    pages = "204",
    year = "2021"
}

@article{An:2020fff,
    author = "An, Haipeng and Lyu, Kun-Feng and Wang, Lian-Tao and Zhou, Siyi",
    title = "{A unique gravitational wave signal from phase transition during inflation*}",
    eprint = "2009.12381",
    archivePrefix = "arXiv",
    primaryClass = "astro-ph.CO",
    doi = "10.1088/1674-1137/ac76a7",
    journal = "Chin. Phys. C",
    volume = "46",
    number = "10",
    pages = "101001",
    year = "2022"
}

@article{Kite:2020uix,
    author = "Kite, Thomas and Ravenni, Andrea and Patil, Subodh P. and Chluba, Jens",
    title = "{Bridging the gap: spectral distortions meet gravitational waves}",
    eprint = "2010.00040",
    archivePrefix = "arXiv",
    primaryClass = "astro-ph.CO",
    doi = "10.1093/mnras/stab1558",
    journal = "Mon. Not. Roy. Astron. Soc.",
    volume = "505",
    number = "3",
    pages = "4396--4405",
    year = "2021"
}

@article{Ford:1977dj,
    author = "Ford, L. H. and Parker, L.",
    title = "{Quantized Gravitational Wave Perturbations in Robertson-Walker Universes}",
    doi = "10.1103/PhysRevD.16.1601",
    journal = "Phys. Rev. D",
    volume = "16",
    pages = "1601--1608",
    year = "1977"
}

@article{Giovannini:2019ioo,
    author = "Giovannini, Massimo",
    title = "{Effective energy density of relic gravitons}",
    eprint = "1908.09679",
    archivePrefix = "arXiv",
    primaryClass = "hep-th",
    reportNumber = "CERN-PH-TH-2019-131, CERN-TH-2019-131",
    doi = "10.1103/PhysRevD.100.083531",
    journal = "Phys. Rev. D",
    volume = "100",
    number = "8",
    pages = "083531",
    year = "2019"
}

@article{Pitrou:2008hy,
    author = "Pitrou, Cyril",
    title = "{The Radiative transfer at second order: A Full treatment of the Boltzmann equation with polarization}",
    eprint = "0809.3036",
    archivePrefix = "arXiv",
    primaryClass = "gr-qc",
    doi = "10.1088/0264-9381/26/6/065006",
    journal = "Class. Quant. Grav.",
    volume = "26",
    pages = "065006",
    year = "2009"
}

@article{Mangilli:2008bw,
    author = "Mangilli, Anna and Bartolo, Nicola and Matarrese, Sabino and Riotto, Antonio",
    title = "{The impact of cosmic neutrinos on the gravitational-wave background}",
    eprint = "0805.3234",
    archivePrefix = "arXiv",
    primaryClass = "astro-ph",
    doi = "10.1103/PhysRevD.78.083517",
    journal = "Phys. Rev. D",
    volume = "78",
    pages = "083517",
    year = "2008"
}
